\documentclass[12pt]{article}
\usepackage[a4paper, margin=0.75in]{geometry}
\usepackage[utf8]{inputenc}         
\usepackage[english]{babel}
\usepackage{lmodern}
\usepackage{graphicx}

\usepackage[colorinlistoftodos]{todonotes}

\usepackage[colorlinks=true]{hyperref}

\usepackage[dvipsnames]{xcolor}

\usepackage[]{color-edits}
\addauthor{UF}{blue}
\newcommand{\ufc}[1]{{\UFcomment{#1}}}

\addauthor{VG}{red}
\newcommand{\vgc}[1]{{\VGcomment{#1}}}

\usepackage{amsthm}
\usepackage{amsmath}
\usepackage{amssymb}
\usepackage{amsfonts}
\usepackage{mathrsfs}
\usepackage{mathtools}
\usepackage{verbatim}
\usepackage{footnote}
\usepackage{lineno}
\usepackage{caption}
\usepackage{tikzsymbols}
\usepackage[capitalize, nameinlink]{cleveref}
\usepackage{tikz}
\usetikzlibrary{quantikz2}
\usepackage{nicematrix}
\usepackage{bm}

\usepackage{icomma}
\usepackage{enumitem}
\usepackage{array}
\usepackage{multirow}
\usepackage{setspace}
\usepackage{euscript}
\usepackage{indentfirst}
\usepackage{epigraph}
\usepackage{fancybox, fancyhdr}
\usepackage{titlesec}
\usepackage{dsfont}
\usepackage{csquotes}

\usepackage{algorithm}              
\usepackage{algorithmicx}           
\usepackage[noend]{algpseudocode}   
\usepackage{listings}

\floatname{algorithm}{Algorithm}

\crefname{starredthm}{\textbf{Theorem}}{}
\Crefname{starredthm}{\textbf{Theorem}}{}

\newtheorem{definition}{Definition}[section]

\newtheorem{theorem}{Theorem}[section]

\newtheorem{proposition}{Proposition}[section]

\newtheorem{corollary}{Corollary}[section]
\newtheorem{lemma}{Lemma}[section]
\newtheorem{observation}{Observation}[section]

\crefname{conjecture}{\textbf{Conjecture}}{}
\crefname{lemma}{\textbf{Lemma}}{}
\crefname{claim}{\textbf{Claim}}{}
\crefname{theorem}{\textbf{Theorem}}{}
\crefname{corollary}{\textbf{Corollary}}{}
\crefname{observation}{\textbf{Observation}}{}
\crefname{proposition}{\textbf{Proposition}}{}
\crefname{assumption}{\textbf{Assumption}}{}

\usepackage{xparse}

\DeclarePairedDelimiterX\brackets[1]{(}{)}{
	
	#1
}
\DeclarePairedDelimiterX\squarebrackets[1]{[}{]}{
	
	#1
}
\DeclarePairedDelimiterX\figbrackets[1]{\{}{\}}{
	
	#1
}

\DeclarePairedDelimiterX\ntrs[1]{\langle}{\rangle}{
	
	#1
}
\DeclarePairedDelimiterX\kets[1]{\lvert}{\rangle}{
	
	#1
}
\DeclarePairedDelimiterX\bras[1]{\langle}{\rvert}{
	
	#1
}
\DeclarePairedDelimiterX\brakets[2]{\langle}{\rangle}{
	
	#1
    \delimsize\vert
    
    #2
}

\DeclarePairedDelimiterX\dprs[2]{\langle}{\rangle}{
	
	#1
    ,
    
    #2
}

\DeclarePairedDelimiterX\ketbras[2]{\lvert}{\rvert}{
	
	#1
    \delimsize\rangle\delimsize\langle
    
    #2
}
\DeclarePairedDelimiterX\qvals[3]{\langle}{\rangle}{
	
	#1
    \delimsize\vert
    #2
    \delimsize\vert
    
    #3
}
\DeclarePairedDelimiterX\qexps[2]{\langle}{\rangle}{
	
	#1
    \delimsize\vert
    #2
    \delimsize\vert
    
    #1
}

\let\P\undefined
\let\o\undefined
\let\O\undefined

\NewDocumentCommand{\P}{o g}{
	\IfNoValueTF{#1}{
		\IfNoValueTF{#2}{
			\mathop{\mathds{P}}
		}{
			\mathop{\mathds{P}}\squarebrackets*{#2}
		}
	}{
		\IfNoValueTF{#2}{
			\mathop{\mathds{P}}_{#1}
		}{
			\mathop{\mathds{P}}_{#1}\squarebrackets*{#2}
		}
	}
}

\NewDocumentCommand{\E}{o g}{
	\IfNoValueTF{#1}{
		\IfNoValueTF{#2}{
			\mathop{\mathds{E}}
		}{
			\mathop{\mathds{E}}\squarebrackets*{#2}
		}
	}{
		\IfNoValueTF{#2}{
			\mathop{\mathds{E}}_{#1}
		}{
			\mathop{\mathds{E}}_{#1}\squarebrackets*{#2}
		}
	}
}

\NewDocumentCommand{\D}{o g}{
	\IfNoValueTF{#1}{
		\IfNoValueTF{#2}{
			\mathop{\mathds{D}}
		}{
			\mathop{\mathds{D}}\squarebrackets*{#2}
		}
	}{
		\IfNoValueTF{#2}{
			\mathop{\mathds{D}}_{#1}
		}{
			\mathop{\mathds{D}}_{#1}\squarebrackets*{#2}
		}
	}
}

\NewDocumentCommand{\cov}{o g g}{
	\IfNoValueTF{#1}{
		\IfNoValueTF{#2}{
			\mathop{\mathrm{cov}}
		}{
			\IfNoValueTF{#3}{
				\mathop{\mathrm{cov}}
			}{
				\mathop{\mathrm{cov}}\brackets*{#2, #3}
			}
		}
	}{
		\IfNoValueTF{#2}{
			\mathop{\mathrm{cov}}_{#1}
		}{
			\IfNoValueTF{#3}{
				\mathop{\mathrm{cov}}_{#1}
			}{
				\mathop{\mathrm{cov}}_{#1}\brackets*{#2, #3}
			}
		}
	}
}

\NewDocumentCommand{\I}{g}{
	\IfNoValueTF{#1}{
		\mathop{\mathds{I}}
	}{
		\mathop{\mathds{I}}\figbrackets*{#1}
	}
}

\NewDocumentCommand{\V}{o g}{
	\IfNoValueTF{#1}{
		\IfNoValueTF{#2}{
			\mathop{\mathds{V}}
		}{
			\mathop{\mathds{V}}\squarebrackets*{#2}
		}
	}{
		\IfNoValueTF{#2}{
			\mathop{\mathds{V}}_{#1}
		}{
			\mathop{\mathds{V}}_{#1}\squarebrackets*{#2}
		}
	}
}

\NewDocumentCommand{\Tr}{o g}{
	\IfNoValueTF{#1}{
		\IfNoValueTF{#2}{
			\mathop{\mathrm{Tr}}
		}{
			\mathop{\mathrm{Tr}}\squarebrackets*{#2}
		}
	}{
		\IfNoValueTF{#2}{
			\mathop{\mathrm{Tr}}_{#1}
		}{
			\mathop{\mathrm{Tr}}_{#1}\squarebrackets*{#2}
		}
	}
}

\NewDocumentCommand{\o}{g}{\operatorname{\mathrm{o}}\IfNoValueTF{#1}{}{\brackets*{#1}}}
\NewDocumentCommand{\O}{g}{\operatorname{\mathrm{O}}\IfNoValueTF{#1}{}{\brackets*{#1}}}
\NewDocumentCommand{\Th}{g}{\operatorname{\Theta}\IfNoValueTF{#1}{}{\brackets*{#1}}}
\NewDocumentCommand{\om}{g}{\operatorname{\omega}\IfNoValueTF{#1}{}{\brackets*{#1}}}
\NewDocumentCommand{\Om}{g}{\operatorname{\Omega}\IfNoValueTF{#1}{}{\brackets*{#1}}}

\NewDocumentCommand{\ntr}{g}{\IfNoValueTF{#1}{}{\ntrs*{#1}}}
\let\ket\undefined
\NewDocumentCommand{\ket}{g}{\IfNoValueTF{#1}{}{\kets*{#1}}}
\let\bra\undefined
\NewDocumentCommand{\bra}{g}{\IfNoValueTF{#1}{}{\bras*{#1}}}
\NewDocumentCommand{\dpr}{g g}{\IfNoValueTF{#1}{}{\IfNoValueTF{#2}{}{\dprs*{#1}{#2}}}}
\let\braket\undefined
\NewDocumentCommand{\braket}{g g}{\IfNoValueTF{#1}{}{\IfNoValueTF{#2}{}{\brakets*{#1}{#2}}}}
\NewDocumentCommand{\ketbra}{g g}{\IfNoValueTF{#1}{}{\IfNoValueTF{#2}{}{\ketbras*{#1}{#2}}}}
\NewDocumentCommand{\qval}{g g g}{\IfNoValueTF{#1}{}{\IfNoValueTF{#2}{}{\IfNoValueTF{#3}{}{\qvals*{#1}{#2}{#3}}}}}
\NewDocumentCommand{\qexp}{g g}{\IfNoValueTF{#1}{}{\IfNoValueTF{#2}{}{\qexps*{#1}{#2}}}}

\newcommand{\mms}{\mathrm{MMS}}

\newcommand{\hB}{\hat{B}}
\newcommand{\hJ}{\hat{J}}

\newcommand{\Pp}{\mathcal{P}}

\title{Asymptotic inapproximability bounds for MMS allocations}
\date{}
\author{Uriel Feige\thanks{Weizmann Institute of Science, Israel. {\tt uriel.feige@weizmann.ac.il}} \and Vadim Grinberg\thanks{Weizmann Institute of Science, Israel. {\tt vadim.grinberg@weizmann.ac.il}}}
\begin{document}

\maketitle

\begin{abstract}
We show that for every sufficiently large number of agents $n$, there exists an additive fair allocation instance with goods, where in every allocation some agent gets at most $1 - \Omega(\frac{1}{\log n})$ fraction of her maximin share (MMS).
The result also applies to chores, where for large enough $n$, there exists $n$-agent instance with additive chores, such that in every allocation some agent gets at least $1 + \Omega(\frac{1}{\log n})$ fraction of her MMS.
\end{abstract}

\section{Introduction}

We consider fair allocations of $m$ indivisible goods to $n$ agents.
Let $M$ denote the set of $m$ items to allocate, and let the set of agents be $N := [n]$.
Every agent $i \in N$ has a \textit{valuation function} $v_i$ defined on the subsets of $M$.
We assume that $v_i$ satisfies $v_i(\varnothing) = 0$, and for every $S_1 \subseteq S_2$ it holds $v_i(S_1) \leq v_i(S_2)$, i.e $v_i$ is monotone and non-decreasing. 
In addition, we assume that every $v_i$ is \textbf{additive}: for every $S\subseteq M$ it holds $v_i(S) = \sum_{e \in S}v_i(e)$.

An \textit{allocation} of items $M$ to agents $N$ is a partition $(P_1, \ldots, P_n)$ of $M$ into $n$ disjoint sets, where agent $i$ ``receives'' the set $P_i$.
We would like this allocation to be \textit{fair}, for a certain definition of fairness.
In this work, we will focus on a share-based notion of fairness called the \textit{maximin share}~\cite{Budish11}, or MMS for short.
\begin{definition}
    Let $\Pp_n$ be the set of all partitions $(P_1, \ldots, P_n)$ of items $M$ into $n$ disjoint sets.
    For an agent $i$ with valuation $v_i$, her \textbf{goods maximin share} is
    \[
        \mms^g(M, v_i, n) = \max_{(P_1, \ldots, P_n)\in \Pp_n}\min_{j \in [n]}v_i(P_j).
    \]
    We will sometimes omit $g$ and write just $\mms(M, v_i, n)$ when the context of goods is clear.
\end{definition}
A partition $(A_1, \ldots, A_n)$ of $M$ is called an \textit{MMS-allocation} if for every agent $i \in N$ it holds $v_i(A_i)\geq \mms(M, v_i, n)$.
That is, each $i$ values the bundle $A_i$ given to her at least as high as her MMS.
We will also consider approximate allocations: for a value $\rho \in (0, 1]$, we say that allocation $(A_1, \ldots, A_n)$ is an $\rho$-MMS allocation, if for every agent $i \in N$ it holds $v_i(A_i) \geq \rho\cdot \mms(M, v_i, n)$.

While our main focus is allocations of goods, we also consider allocations of chores.
In this setting, each agent $i \in N$ has an additive cost function $c_i$, defined on the subsets of $M$, satisfying $c_i(\varnothing) = 0$ and $c_i(S_1) \leq c_i(S_2)$ for every $S_1\subseteq S_2$.
The MMS for chores is defined as follows.

\begin{definition}
    Let $\Pp_n$ be the set of all partitions $(P_1, \ldots, P_n)$ of items $M$ into $n$ disjoint sets.
    For an agent $i$ with cost function $c_i$, her \textbf{chores maximin share} is
    \[
        \mms^c(M, c_i, n) = \min_{(P_1, \ldots, P_n)\in \Pp_n}\max_{j \in [n]}c_i(P_j).
    \]
\end{definition}
For \(\rho\ge1\), an allocation $(A_1, \ldots, A_n)$ is called a \(\rho\)-MMS allocation for chores if for every agent \(i \in N\) it holds \(c_i(A_i)\le\rho \cdot \mms^c(M, c_i, n)\).

\subsection{Our results}

\label{sec:results}

There are known examples showing that with additive valuations and $n \ge 3$ agents, MMS allocations need not exist. The first such examples were given in~\cite{KPW18-1}. Later examples gave explicit upper bounds on $\rho$ for $\rho$-MMS allocations, which differs based on the number of participating agents.
For $n = 3$ agents, \cite{FST21} gave an upper bound $\rho \leq \frac{39}{40}$ for goods and a lower bound $\rho \geq \frac{44}{43}$ for chores.
When $n = 4$, \cite{EG26} showed an upper bound $\rho \leq \frac{20}{21}$ for goods and $\rho \geq \frac{31}{30}$ for chores.
For general $n$, \cite{FST21} showed an upper bound of $1 -  \frac{1}{n^4}$ for goods, which was improved to $1-\Omega(\frac{1}{\log^2 n})$ in \cite{EG26}, who also provided an analogous lower bound of $1+\Omega(\frac{1}{\log^2 n})$ for chores. 

On the positive side, following a long line of work, for goods it is known that $\frac{7}{9}$-MMS allocations exist, and moreover, can be found in polynomial time~\cite{huang2025}. Better goods ratios are known to hold for $n=3$ (a ratio of $\frac{11}{12}$~\cite{FeNo22}), and for $n=4$ (a ratio of $\frac{4}{5}$~\cite{GhodsiHSSY22}).
As for chores, the best-known guarantee for all $n$ is $\frac{13}{11}$ by \cite{HSH23}, with ratios of $\frac{19}{18}$ for $n = 3$ by \cite{FeNo22} and $\frac{20}{17}$ for $n = 4$ by \cite{HSH23}.

Recent work of the authors \cite{FG26-large}, and independently \cite{Lin-large}, showed that as number of agents $n$ grows, the MMS approximation ratio $\rho = \rho_n$ for goods tends to $1$, and \cite{Lin-large} additionally proved the same for chores.
Both papers gave upper bounds on the convergence rate of $\rho_n$ with respect to $n$, with \cite{FG26-large} establishing a stronger bound of $1 - \rho_n = O(\frac{\log\log n}{\sqrt{\log n}})$ for goods, and \cite{Lin-large} giving a rate $\rho_n - 1 = O((\frac{\log\log n}{\log n})^{1/24})$ for chores. (These are the bounds that are posted in these versions of these papers. In our revised version of \cite{FG26-large}, we will present stronger positive bounds for both goods and chores.)
The remaining question was, what is an optimal approximation ratio as a function of $n$, for sufficiently large $n$.

Our main result is further improvement of MMS impossibility bounds for large $n$.
\begin{theorem}\label{thm:main}
    For every sufficiently large integer $n$, there exists a goods fair allocation instance with additive valuations, such that in any allocation some agent gets at most $1 - \Omega(\frac{1}{\log n})$ fraction of her MMS.
\end{theorem}

Our construction also extends to indivisible additive chores, where we get the same bound.
\begin{corollary}\label{thm:chores}
    For every sufficiently large integer $n$, there exists a chores fair allocation instance with additive valuations, such that in any allocation some agent pays at least $1 + \Omega(\frac{1}{\log n})$ fraction of her MMS.
\end{corollary}


\subsection{Further related work}

Fair division has been extensively studied in multiple different settings.
In our work, we focus specifically on indivisible goods and chores, and use MMS as our notion of fairness.
For work on divisible items, see for example~\cite{Brams_Taylor_1996} for goods and~\cite{peterson2009chore} for chores.
For additional work on fair allocation of indivisible items, including envy-based notions like EF1 and EFX, see for example~\cite{AzLiMoWu22,  AmanatidisSurvey23}.
There has also been a plenty of work done on fair allocations for valuations beyond additive, i.e submodular, XOS and subadditive classes from the complement free hierarchy \cite{LLN},  
which is beyond the scope of this work.

For additive valuations and every $n \geq 3$, there are examples in which MMS allocations do not exist~\cite{KPW18-1}. {There has been a long line of work investigating the highest fraction of the MMS for goods that can be guaranteed to each agent for arbitrary $n \geq 3$, and it is known to be between $\frac{7}{9}$~\cite{huang2025} and $\frac{20}{21}$~\cite{EG26}.}
For chores, the corresponding fraction is between $\frac{31}{30}$~\cite{EG26} and $\frac{13}{11}$~\cite{HSH23}.

Positive results for $n = 3, 4$ agents, as well as both upper and lower bounds for instances with large number of agents $n$, have been covered in the subsection above.
In \cref{sec:discussion} we compare our approach to previous impossibility results of \cite{KPW18-1,FST21,EG26} in more detail.

\section{Main proof}

\label{sec:mainproof}

Let $N$ denote the set of $n$ agents, and $M$ denote the set of $m$ indivisible goods.
We will first construct a sequence of difficult examples for some values of $n$ and $m = m(n)$, and then extend it to arbitrary $n$ that are sufficiently large.
In this section, we prove the following theorem.
\begin{theorem}[Impossibility for goods]\label{infseq}
    For infinitely many integers $n$, there exists an allocation instance with $n$ agents, each with one of two additive valuation functions over $m = 4n$ goods, in which every allocation gives some agent at most $1 - \frac{1}{96\log n}$ 
    fraction of her MMS.
\end{theorem}

\subsection{The input instance}
There are two additive valuations, $v_0$ and $v_1$, which define agent types.
Half the agents have valuation $v_0$ (agents of type $0$), and another half have $v_1$ (agents of type $1$).
Both valuations share a positive \textbf{base} additive valuation function $w$.
In contrast, each valuation function has its own non-negative additive \textbf{deficit} function $d_\tau$ (for valuation type $\tau \in \{0, 1\}$).
\begin{definition}
    For $\tau \in \{0, 1\}$, the valuation function $v_\tau$ is defined as follows.
    For every $e \in M$,
    \[
        v_\tau(e) := 4w(e) - d_\tau(e).
    \]
\end{definition}

We first describe the base valuation $w$.
It is convenient to think of the items as being arranged in $\ell + 1$ levels, for a given parameter $\ell$.
For $0 \leq k \leq \ell$, level $k$ contains $6\cdot 2^k$ main items, and some additional items defined later.
Each level $k$ has three main types of items:
\begin{itemize}
    \item $3\cdot 2^k$ items are referred to as \textbf{average} for this level, each has $w$-value $8k + 3$;
    \item $2\cdot 2^k$ items are referred to as \textbf{small} for this level, each has $w$-value $8k + 2$;
    \item $2^k$ items are referred to as \textbf{large} for this level, and each has $w$-value $8k + 5$.
\end{itemize}
In addition, each level $0 \leq k \leq \ell$ has \textbf{filler} items, of the following values.
We think of level $0$ as being at the top, and level $\ell$ as being at the bottom.
Let $W := 24\ell + 17$ {(which is the smallest value that makes the values of filler items positive and divisible by~8)}.
\begin{itemize}
    \item \textbf{Top} filler item. Level $0$ has one filler item of $w$-value $W - 9 = 24\ell + 8$.
    \item \textbf{Intermediate} filler items.
    For every $0 \leq k \leq \ell - 1$, level $k$ has $3\cdot 2^k$ filler items, each of $w$-value {$W - 9 - 8k - 2\cdot 8(k + 1) = 24(\ell-k) - 8$.}
    In particular, level $0$ has three filler items of base value $W - 25$, in addition to the filler item of base value $W - 9$.
    \item \textbf{Bottom} filler items.
    Level $\ell$ has $2^\ell$ filler items of value $W - 9 - 3\cdot 8\ell = 8$.
\end{itemize}
We set the number of agents $n$ equal to the total number of filler items, i.e
\[
    n = 1 + \sum_{k = 0}^{\ell - 1} 3\cdot 2^k + 2^\ell = 1 + 3(2^\ell - 1) + 2^\ell = 2^{\ell + 2} - 2.
\]
The total number of main items is 
\[\sum_{k = 0}^\ell6\cdot 2^k = 6(2^{\ell + 1} - 1) = 3n,
\]
so the total number of items in this instance is exactly $4n$.

\begin{observation}\label{totalval}
    The total value of all items is $n\cdot W$.
    As a corollary, $\mms(M, w, n) \leq W$.
\end{observation}
\begin{proof}
    For each level $k$, let $A_k = 3\cdot 2^k(8k + 3)$ be the total $w$-value of its average items.
    By construction, its small and large items also have the total $w$-value $A_k$, hence the total $w$-value of the main items is $2\sum_{k = 0}^\ell A_k$.

    This is exactly the total value that all $n$ filler items together miss from $n\cdot W$.
    Indeed, the top filler item misses $9 = A_0$.
    For every intermediate filler item at level $k$, it misses $9 + 8k + 2\cdot 8(k + 1) = (8k + 3) + 2(8(k + 1) + 3)$.
    Summing over all $3\cdot 2^k$ intermediate filler items at that level gives $A_k + A_{k + 1}$.
    Finally, for the $2^\ell$ bottom filler items, total missing value is $2^\ell(24\ell + 9) = A_\ell$.
    Adding all the missing values gives exactly $2\sum_{k = 0}^\ell A_k$.
    The claim follows.
\end{proof}

In fact, MMS w.r.t $w$ is exactly $W$.
We present two MMS partitions certifying it. {In our MMS partitions, every bundle has three main items and one filler item.} 

\begin{definition}
    Call a bundle \textbf{top}, \textbf{intermediate}, or \textbf{bottom} if it contains exactly one filler item and that item is top, intermediate, or bottom, respectively. The level of such bundle is the level of its filler item. Write \(\alpha_k, \sigma_k, \lambda_k\) for average, small, and large item at level \(k\), respectively.
\end{definition}

For a given filler item $f$, we describe a \textbf{composition} of a bundle containing $f$ by listing the types of main items accompanying it.
For example, $(\alpha_k, \alpha_k, \alpha_k)$ denotes a bundle containing $f$ and three average items from level $k$, and $(\sigma_k, \sigma_k, \lambda_k)$ denotes a bundle containing $f$, two small and one large item from level $k$.
Repeated symbols denote distinct items of the indicated type.
\begin{observation}\label{wmms}
The base valuation \(w\) admits two MMS partitions \(P_0\) and \(P_1\),
described below. Each row gives the three main items accompanying the
indicated filler item and the number of such bundles. 
For intermediate
bundles, the number is given for each level \(0\le k<\ell\) of the
indicated parity. 
Every bundle in both partitions has \(w\)-value \(W\), so $\mms(M, w, n) = W$.

\begin{center}
\normalfont
\setlength{\tabcolsep}{4pt}
\renewcommand{\arraystretch}{1.15}
\begin{tabular}{@{}l| lr @{\qquad} lr@{}}
 & \multicolumn{2}{c}{\textbf{Partition \(P_0\)}}
 & \multicolumn{2}{c}{\textbf{Partition \(P_1\)}} \\
\textbf{Bundle}
 & \textbf{Main items} & \textbf{Count}
 & \textbf{Main items} & \textbf{Count} \\
\hline
Top
 & \((\alpha_0, \alpha_0, \alpha_0)\) & \(1\)
 & \((\sigma_0, \sigma_0, \lambda_0)\) & \(1\) \\[2pt]
Intermediate, even \(k\)
 & \((\sigma_k, \sigma_{k+1},  \lambda_{k+1})\) & \(2\cdot 2^{k}\)
 & \((\alpha_k, \alpha_{k+1}, \alpha_{k+1})\) & \(3\cdot2^k\) \\
 & \((\lambda_k, \sigma_{k+1}, \sigma_{k+1})\) & \(2^k\)
 & & \\[2pt]
Intermediate, odd \(k\)
 & \((\alpha_k, \alpha_{k+1}, \alpha_{k+1})\) & \(3\cdot2^k\)
 & \((\sigma_k, \sigma_{k+1}, \lambda_{k+1})\) & \(2\cdot 2^{k}\) \\
 & &
 & \((\lambda_k, \sigma_{k+1}, \sigma_{k+1})\) & \(2^k\) \\[2pt]
Bottom, even \(\ell\)
 & \((\sigma_\ell, \sigma_\ell, \lambda_\ell)\) & \(2^\ell\)
 & \((\alpha_\ell, \alpha_\ell, \alpha_\ell)\) & \(2^\ell\) \\
Bottom, odd \(\ell\)
 & \((\alpha_\ell, \alpha_\ell, \alpha_\ell)\) & \(2^\ell\)
 & \((\sigma_\ell, \sigma_\ell, \lambda_\ell)\) & \(2^\ell\)
\end{tabular}
\end{center}
\end{observation}
\begin{proof}
For a main item $e$ at level $k$, we call its \textbf{offset} the value $w(e) - 8k \in \{2, 3, 5\}$.

We first verify the \(w\)-value of every bundle in the table. 
In both \(P_0\) and \(P_1\), the three main items accompanying a filler item are either three average items or two small items and one large item. 
In the first case, their offsets sum up to \(3 + 3 + 3 = 9\). In the second case, they also sum up to \(2 + 2 + 5 = 9\). 
So, if the three main items come from levels \(k_1, k_2 , k_3\), their total \(w\)-value is
\[
8(k_1 + k_2 + k_3 ) + 9.
\]
The level sum is \(0\) for the top bundle, \(3k+2\) for an intermediate bundle at level \(k\), and \(3\ell\) for a bottom bundle. In each case, the definition of the filler item values gives the bundle value \(W\).

It remains to check that each partition uses every item exactly once. 
Level \(k\) contains \(2^k\) triples of each composition, \((\alpha_k, \alpha_k, \alpha_k)\) and \((\sigma_k, \sigma_k, \lambda_k)\). 
In either partition, top bundle takes one triple at level \(0\), leaving the other. 
At each level \(0\leq k<\ell\), use the three items of each remaining triple in three distinct intermediate bundles. 
By the table, completing these bundles takes either six average items or four small and two large items from level \(k+1\). 
Thus each triple uses two triples of the same composition at the next level. 
The \(2^k\) remaining triples at level \(k\) then fill all \(3\cdot2^k\) intermediate bundles and leave exactly \(2^{k + 1}\) triples of the other composition at level \(k+1\). At level \(\ell\), give one remaining triple to each of the \(2^\ell\) bottom filler items.

Thus \(P_0\) and \(P_1\) are partitions into \(n\) bundles of value \(W\). Since \(\mms(M, w, n)\le W\) by \cref{totalval}, both are MMS partitions.
\end{proof}

We will now show that $P_0, P_1$ are the only MMS partitions witnessing $\mms(M, w, n)$.
\begin{lemma}\label{wunique}
    Up to permutation of items of the same type at the same level, $P_0$ and $P_1$ are the only MMS partitions witnessing $\mms(M, w, n)$.
\end{lemma}
\begin{proof}
    Let $P$ be the third MMS partition, different from $P_0, P_1$.
    By \cref{totalval} and \cref{wmms}, $w(M) = nW$ and $\mms(M, w, n) = W$, so every bundle of $P$ has value $W$.

    First, we consider what such a bundle can contain.
    Every filler item has $w$-value divisible by $8$. 
    At the same time, $W \equiv 1\ (\mathrm{mod}\ 8)$, so the bundle must contain some main items.
    Main items have offsets $\{2, 3, 5\}$, and no sum of at most two of these offsets is $1$ modulo $8$, so every bundle contains at least three main items.
    On the other hand, since there are exactly $3n$ main items, every bundle must contain exactly three.
    These three have total value at most $3\cdot (8\ell + 5) = W - 2$, so every bundle also needs a filler item.
    There are $n$ filler items, giving exactly one per bundle.

    The three main-item offsets sum to a number in $\{6, \ldots, 15\}$ which must have residue $1$ modulo $8$.
    The only such option is $9$, hence the only possible offset combinations are
    \[
        3 + 3 + 3 \qquad\text{and}\qquad 2 + 2 + 5.
    \]
    Thus, each filler item is accompanied by either three average items or two small items and one large item.
    It remains to determine which levels do each of these items come from.
    
    Let $f$ be the filler item in a bundle of $w$-value $W$, and let $k_1, k_2, k_3$ be the levels of its three main items.
    Since the sum of main-item offsets is exactly $9$, it holds
    \[
        W = w(f) + 8(k_1 + k_2 + k_3) + 9.
    \]
    It follows that
    \begin{itemize}
        \item for top bundle it must hold $k_1 + k_2 + k_3 = 0$;
        \item for intermediate bundle at level $k$ it must hold $k_1 + k_2 + k_3 = 3k + 2$;
        \item for bottom bundle it must hold $k_1 + k_2 + k_3 = 3\ell$.
    \end{itemize}

    Now, order the bundles of $P$ by decreasing value of their filler items. 
    The top bundle comes first, followed by the intermediate bundles in order of increasing level, and finally the bottom bundles. 
    The top bundle must take all three main items from level \(0\). Its composition therefore agrees with \(P_0\) if it takes \((\alpha_0, \alpha_0, \alpha_0)\), and with \(P_1\) if it takes \((\sigma_0, \sigma_0, \lambda_0)\). 
    Denote the partition with the same top composition by \(P_\tau\), where $\tau \in \{0, 1\}$.

    Consider the first group of bundles where \(P\) differs from \(P_\tau\). 
    Within a group, filler items are interchangeable, so difference means that some composition occurs a different number of times.

    Suppose first that this group consists of the intermediate bundles at level \(k\). 
    All preceding groups have the same compositions in both partitions, so they have used the same number of main items of each type at each level. 
    By \cref{wmms}, all levels below \(k\) have therefore been exhausted, and exactly \(3\cdot2^k\) main items remain at level \(k\). 
    Each of the \(3\cdot2^k\) intermediate bundles needs at least one of them: three items from levels \(k+1\) or higher would have level sum at least \(3k+3\), exceeding \(3k+2\). 
    Hence each bundle takes exactly one item at level \(k\). 
    Its other two items have levels at least \(k+1\) and level sum \(2k+2\), so both come from level \(k+1\).

    Now the type of the level-\(k\) item determines the entire composition. 
    An \(\alpha_k\) requires two \(\alpha_{k+1}\) items, a \(\sigma_k\) requires one \(\sigma_{k+1}\) and one \(\lambda_{k+1}\), and a \(\lambda_k\) requires two \(\sigma_{k+1}\) items. 
    Thus the number of bundles of each composition is determined by the number of remaining items of each type at level \(k\). 
    These numbers agree with \(P_\tau\), contradicting the choice of this group.

    Finally, if the first difference were among the bottom bundles, all preceding groups would again have used the same items up to the permitted permutations. 
    The remaining items at level \(\ell\) are therefore either all average or all small and large, as in \(P_\tau\). 
    In the first case every bottom bundle must take three average items. 
    In the second every bottom bundle must take two small items and one large item. Thus the bottom compositions also agree.

    As a result, no group can differ, and \(P\) coincides with \(P_\tau\) up to permutations of items of the same type at the same level, proving the lemma.
\end{proof}

We now describe the deficit functions $d_\tau$ for $\tau \in \{0, 1\}$.
\begin{definition}\label{def:deficits}
Let $\tau \in \{0,1\}$. For every filler item $f$, define
\[
    d_\tau(f) =
    \begin{cases}
        3, & \text{if $f$ is the top filler item},\\
        2, & \text{if $f$ is an intermediate filler item},\\
        0, & \text{if $f$ is a bottom filler item}.
    \end{cases}
\]
For a main item $e$ at level $k$, define $d_\tau(e)$ according to the
following table.
\[
    \begin{array}{l|cc}
                            & k \text{ even} & k \text{ odd} \\ \hline
        e \text{ is average}        & \tau & 1-\tau   \\
        e \text{ is small or large} &  1-\tau  & \tau
    \end{array}
\]
So, $d_0 = d_1$ for filler items, and for main items, $d_0$ is $1$ for even-level small/large items and odd-level average items, while $d_1$ is $1$ for odd-level small/large items and even-level average items.
\end{definition}
\begin{observation}\label{vval}
    For both $\tau\in \{0, 1\}$, $v_\tau(M) = n(4W - 3)$ .
\end{observation}
\begin{proof}
    Fix $\tau \in \{0, 1\}$.
    Since $w(M) = Wn$ by \cref{totalval}, and $v_\tau(M) = 4w(M) - d_\tau(M)$, it suffices to show that $d_\tau(M) = 3n$.

    At each level $k$, type $\tau$ assigns deficit one either to all average items or to all small and large items.
    In either case, exactly $3\cdot 2^k$ of the $6\cdot 2^k$ main items at level $k$ have deficit one.
    Thus, exactly half of the $3n$ main items contribute a deficit, giving a total of $3n/2$.

    Among the filler items, the top contributes $3$, each of the $3(2^\ell - 1)$ intermediate contributes $2$, and the bottom contribute zero. Their total deficit is therefore $3 + 2\cdot 3(2^\ell - 1) = 3\cdot 2^{\ell + 1} - 3 = 3n/2$, where we used $n = 2^{\ell + 2} - 2$.
    The claim follows.
\end{proof}

{\cref{vval} implies that $\mms(M, v_\tau, n)\leq 4W - 3$.}
{In fact,} $4W - 3$ is the actual MMS value for both $v_0$ and $v_1$.
Furthermore, each of the original two MMS partitions $P_0, P_1$ of \cref{wmms} is the unique MMS partition of one of these valuations.
\begin{definition}
    For $\tau \in \{0, 1\}$ and $B\subseteq M$,  $B$ is \textbf{acceptable} for $v_\tau$ if $v_\tau(B) \geq \mms(M, v_\tau, n)$.
\end{definition}

\begin{lemma}\label{vmms}
    For each $\tau \in \{0, 1\}$, $\mms(M, v_\tau, n) = 4W - 3$.
    Furthermore, partition $P_\tau$ is the MMS partition of $v_\tau$, and contains only $2^\ell$ bundles acceptable for $v_{1 - \tau}$. 
\end{lemma}
\begin{proof}
    Fix $\tau \in \{0, 1\}$ and let $\mu = 4W - 3$.
    By \cref{vval}, $\mms(M, v_\tau, n) \leq \mu$. 
    We show that the only partition attaining this bound (up to permutations of items of the same {type} at the same level) is exactly one of the two partitions from \cref{wmms}.

    First, consider any partition in which every bundle has $v_\tau$-value at least $\mu$.
    If a bundle $B$ had $w(B) < W$, then
    \[
    v_\tau(B)=4w(B)-d_\tau(B)\le 4(W-1)=\mu-1.
    \]
    Thus, by $w(M) = nW$, every bundle must have $w$-value exactly $W$.
    By \cref{wunique}, the partition must then be $P_0$ or $P_1$, up to permutations of items of the same type at the same level.

    Next, we compute the values of the bundles in \(P_\tau\), it suffices to determine the deficits.
    In the top bundle, all three main items have \(d_\tau\)-deficit zero. 
    In an intermediate bundle at level \(k\), the item from level \(k\) has deficit one. 
    Indeed, in \(P_0\) this item is small or large at an even level and average at an odd level, and in \(P_1\) the choices are reversed. 
    The two items from level \(k+1\) belong to the same group (average or small/large) as the level-\(k\) item, so the change of parity gives both of them deficit zero. Finally, the bottom bundles follow the same parity rule at level \(\ell\), and all three of their main items come from that level. 
    Hence each has deficit one.

    The three main items therefore contribute total \(d_\tau\)-deficit \(0\), \(1\), or \(3\) according as the bundle is top, intermediate, or bottom. 
    Since \(d_0(e)+d_1(e)=1\) for every main item \(e\), their total deficit for the other type $1 - \tau$ is \(3\), \(2\), or \(0\), respectively.
    Adding the filler-item deficit, which is the same for both types, gives the following values for \(B\in P_\tau\), using $\mu = 4W - 3$ and $v_\tau(B) = 4w(B) - d_\tau(B)$.
\begin{center}
\begin{tabular}{l|ccc|cc}
\textbf{Bundle \(B\)} & \textbf{Filler deficit}
    & \(d_\tau(B)\) & \(d_{1-\tau}(B)\)
    & \(v_\tau(B)\) & \(v_{1-\tau}(B)\) \\
\hline
Top          & \(3\) & \(3\) & \(6\) & \(\mu\) & \(\mu-3\) \\
Intermediate & \(2\) & \(3\) & \(4\) & \(\mu\) & \(\mu-1\) \\
Bottom       & \(0\) & \(3\) & \(0\) & \(\mu\) & \(\mu+3\)
\end{tabular}
\end{center}
Thus \(P_\tau\) attains value \(\mu\) for \(v_\tau\) at every bundle, implying that $\mms(M, v_\tau, n) = \mu$.
The same table with the roles of the two types exchanged shows that the top bundle of $P_{1 - \tau}$ is worth only $\mu  - 3$ to $v_\tau$.
Hence \(P_\tau\) is the unique MMS partition of \(v_\tau\), up to the permitted permutations.

At the same time, the table above shows that the bundles of \(P_\tau\) acceptable for \(v_{1-\tau}\) are exactly its bottom bundles, of which there are \(2^\ell\).
The lemma follows.
\end{proof}

\subsection{Nonexistence of MMS allocations}

We will now show that every MMS allocation with valuations of type $v_0, v_1$ must use one of partitions $P_0, P_1$, and characterize the numbers of agents of each type for which an MMS allocation exists.
We then apply this characterization when the two types are equally numerous.

\begin{lemma}\label{nomms}
    Let $n_0$ and $n_1$ be the numbers of agents of types $0$ and $1$ respectively, where $n_0 + n_1 = n$.
    The instance admits an MMS allocation if and only if 
    \[
        \min\{n_0, n_1\} \leq 2^\ell.
    \]
\end{lemma}
\begin{proof}
    Let $\mu = 4W - 3$ {denote} the MMS value of both $v_0$ and $v_1$.
    Suppose that \((B_1, \ldots, B_n)\) is an MMS allocation.
    Similarly to \cref{vmms}, if some bundle \(B_i\) had \(w(B_i)<W\), then $v_i(B_i) \leq \mu - 1$ for agent $i$ of either type.
    Thus, every bundle has $w$-value exactly $W$.
    By \cref{wunique},  the underlying partition is therefore \(P_\tau\) for some \(\tau\in\{0, 1\}\), up to permutations of items of the same type at the same level.
    
    By \cref{vmms}, only $2^\ell$ bundles of \(P_\tau\) are acceptable to agents of type \(1-\tau\), so each of the \(n_{1-\tau}\) agents of that type must receive one of them. 
    Thus, \(n_{1-\tau}\le 2^\ell\), and \(\min\{n_0, n_1\}\le 2^\ell\).

    Conversely, suppose that \(\min\{n_0, n_1\}\le 2^\ell\), and choose \(\tau\) so that \(n_{1-\tau}\le 2^\ell\). Take partition \(P_\tau\) and give each agent of type \(1-\tau\) a distinct acceptable bundle. By \cref{vmms}, there are enough such bundles.
    Give the remaining $n - n_{1 - \tau} = n_\tau$ bundles of $P_\tau$ arbitrarily to agents of type \(\tau\).
    Every bundle of \(P_\tau\) is worth \(\mu\) to that type, so every agent receives at least her MMS.
\end{proof}

\begin{proof}[Proof of \cref{infseq}]
    Take $n_0 = n_1 = n/2$.
    For every $\ell \geq 1$, 
    \[
\frac n2=2^{\ell+1}-1>2^\ell.
\]
Hence, by \cref{nomms} MMS allocation is not possible.
Since all item values are integers, every allocation gives some agent value at most \(\mu-1\).
As \(W=24\ell+17\) and \(n\ge2^{\ell+1}\), we have
\[
\mu=96\ell+65\le96\log n.
\]
The fraction of MMS received by that agent is therefore at most
\[
\frac{\mu-1}{\mu}
=1-\frac1\mu
\le 1-\frac{1}{96\log n}.
\]
As \(\ell\) is arbitrary, this gives infinitely many integers \(n\), with exactly \(4n\) items in each instance.
\end{proof}

The impossibility result extends trivially to chores.
\begin{corollary}[Impossibility for chores]\label{infseqchores}
    For infinitely many integers $n$, there exists an instance with $n$ agents, two additive valuation types and $m = 4n$ chores, in which every allocation gives some agent at least $1 + \frac{1}{96\log n}$
    fraction of her MMS.
\end{corollary}
\begin{proof}
    Fix \(\ell\ge1\) and take the instance from \cref{infseq}, with \(n=2^{\ell+2}-2\) agents, where there are \(n/2\) of each type $0$ and $1$, and \(m=4n\) items. 
    Regard the items as chores. 
    For each type \(\tau\in\{0, 1\}\), define the additive cost function on $e\in M$:
    \[
c_\tau(e)=4w(e)+d_\tau(e),
\]
so for every bundle \(B\subseteq M\),
\[
c_\tau(B)+v_\tau(B)=8w(B).
\]
On a bundle of \(w\)-value \(W\), a goods value below \(4W-3\) turns into a chore cost above \(4W+3\).

We first show that the chore MMS of each type is \(\mu_c:=4W+3\). 
In the MMS partition $P_\tau$ from \cref{wmms}, every bundle \(B\) has \(w(B)=W\) and \(v_\tau(B)=4W-3\). 
Hence every bundle has cost \(c_\tau(B)=4W+3=\mu_c\). 
In particular, \(c_\tau(M)=n\mu_c\), so every partition into \(n\) bundles contains a bundle of cost at least \(\mu_c\). The MMS partition witnessing $\mms^g(M, v_\tau, n)$ attains this cost for every bundle, proving \(\mathrm{MMS}^{c}(M, c_\tau, n)=\mu_c\).

Suppose there exists an allocation in which every agent incurred cost at most \(\mu_c\). 
By the same argument as in the proof of \cref{nomms}, any bundle \(B\) with \(w(B)>W\) would have cost at least \(4(W+1)>\mu_c\) for either type.
Thus every allocated bundle has \(w\)-value exactly \(W\). 
For each agent of type \(\tau\), her allocated bundle \(B\) must therefore satisfy
\[
v_\tau(B)=8W-c_\tau(B)\ge 8W-\mu_c=4W-3.
\]
The same allocation then gives every agent her goods MMS, which contradicts \cref{nomms} because \(n/2=2^{\ell+1}-1>2^\ell\).

Since all costs are integers, every allocation gives some agent cost at least \(\mu_c+1\). 
As \(W=24\ell+17\) and \(n\ge 2^{\ell+1}\), we have \(\mu_c=96\ell+71\le96\log n\). That agent’s cost is therefore at least
\[
\frac{\mu_c+1}{\mu_c}
=1+\frac1{\mu_c}
\ge 1+\frac1{96\log n}
\]
times her chore MMS. Choosing different \(\ell\) gives infinitely many such instances with $n$ agents.
\end{proof}

\section{Extension to arbitrary $n$}

\label{sec:extend}

We first determine which numbers of agents the construction of \cref{sec:mainproof} already allows. 
Then, we slightly modify the instance, so that it accommodates arbitrary integers $n$ that are sufficiently large.
We will describe the extension for goods, for chores it is completely analogous.

\subsection{Dummy items}

\label{sec:dummy}

Write \(b=2^\ell\). 
By \cref{vmms} and \cref{nomms}, every MMS allocation uses one of the partitions \(P_\tau\). 
Its \(3b-2\) top and intermediate bundles are acceptable only to agents of type \(\tau\), while its \(b\) bottom bundles are acceptable to both types.

Add \(\Delta\) dummy items, each of $w$-value \(W\) and deficit \(3\) for both types, and let \(n=4b-2+\Delta\). 
Each type $\tau$ extends its MMS partition $P_\tau$ by taking the dummy items as singletons. 
All \(n\) bundles then have value \(\mu=4W-3\), so the MMS remains \(\mu\). 
Conversely, as in \cref{nomms}, every bundle in an MMS allocation must have base value exactly \(W\). 
Since all base values are positive, each dummy item must be a singleton. Hence an MMS allocation exists exactly when one type has at least \(3b-2\) agents.
Taking $n_0, n_1$ as close as possible therefore gives an instance with no MMS allocation for every
\[
4b-2\le n\le 6b-6. \tag{$I$} \label{I}
\]
At the upper endpoint of (\ref{I}) there are \(3b-3\) agents of each type and \(2b-4\) dummy items.

This also gives the agent-redundancy interpretation. 
For any fixed \(n\) in (\ref{I}), form a pool of \(3b-3\) agents of each type. 
Every choice of \(n\) recipients from this pool fails to admit an MMS allocation, since neither type can supply the \(3b-2\) recipients required by the top and intermediate bundles.
Here each recipient’s MMS is computed with respect to \(n\) bundles.

\subsection{Modifying the last levels}

\label{sec:alln}

The construction in \cref{sec:dummy} gives an instance with no MMS allocation for every \(n\) in (\ref{I}) when \(b\) is a power of two. Now fix any \(n\ge14\), and set
\[
b=\left\lfloor\frac{n+2}{4}\right\rfloor,
\qquad \Delta=n-(4b-2).
\]
Then \(b\ge4\) and \(0\le\Delta\le3\), so \(4b-2\le n\le4b+1\le6b-6\). Thus \(n\) lies in (\ref{I}), but the chosen \(b\) need not be a power of two. We therefore modify the construction so that, for every integer \(b\ge4\), each type \(v_\tau\) has an MMS partition into \(4b-2\) bundles, of which exactly \(b\) are acceptable to the other type. Adding \(\Delta\) dummy items will then give the desired instance for \(n\) agents.

In \cref{sec:mainproof}, all bottom fillers occur at level \(\ell\), so their number is \(2^\ell\). 
We allow bottom fillers at both levels \(\ell-1\) and \(\ell\). 
A bottom filler at level \(k\) has $w$-value \(W-9-3\cdot 8k\), chosen so that three main items from its own level with total offset \(9\) complete its bundle to base value \(W\).

Choose \(\ell\) so that \(L:=2^{\ell-1}<b\le 2^\ell\), and let \(s=b-L\). 
Set \(W=24\ell+17\). 
Take all items at levels \(0, 1, \ldots, \ell-2\) exactly as in  \cref{sec:mainproof}. 
The following table gives the complete list of items at the last two levels. 
Each entry is the number of items of the indicated type.
\begin{center}
\begin{tabular}{c|ccc|cc}
Level & Average & Small & Large & Intermediate fillers & Bottom fillers \\
\hline
$\ell-1$ & $3L$ & $2L$ & $L$  & $3s$ & $L-s$ \\
$\ell$   & $6s$ & $4s$ & $2s$ & $0$  & $2s$  \\
\end{tabular}
\end{center}

At level \(k\), average, small, and large items have base values \(8k+3\), \(8k+2\), and \(8k+5\), respectively. An intermediate filler at level \(\ell-1\) has base value \(16\). A bottom filler has base value \(32\) at level \(\ell-1\) and \(8\) at level \(\ell\).
All deficits are as in \cref{def:deficits}. 

Since \(\sum_{k=0}^{\ell-2}2^k=L-1\), the levels below \(\ell-1\) contain \(3(L-1)\) intermediate fillers and \(6(L-1)\) main items. Including the top filler and the items in the table, and using \(L+s=b\), we obtain
\[
\begin{aligned}
\#\{\text{bottom fillers}\}
  &= (L-s)+2s=b,\\
\#\{\text{top and intermediate fillers}\}
  &= 1+3(L-1)+3s=3b-2,\\
\#\{\text{main items}\}
  &= 6(L-1)+6L+12s=3(4b-2).
\end{aligned}
\]
Thus there are \(4b-2\) fillers in total and exactly three times as many main items.

Consider a partition into \(4b-2\) bundles of base value \(W\). 
By the residue and counting argument in \cref{wunique}, each bundle contains one filler together with either three average items, or two small items and one large item. 
Fix the composition of the top bundle. 
Through levels $0$ to \(\ell-2\), both the numbers of intermediate fillers and the supplies of main items needed to complete them are the same as in \cref{sec:mainproof}. The proof of \cref{wunique} therefore forces the same bundle compositions at all levels $0$ to $\ell - 2$. 
The remaining main items at level \(\ell-1\) form \(L\) triples of the same composition.

Only levels \(\ell-1\) and \(\ell\) now remain. 
A bottom filler at level \(\ell-1\) requires its three main-item levels to sum to \(3(\ell-1)\), so it takes three items from that level. 
An intermediate filler at level $\ell - 1$ requires level sum \(3(\ell-1)+2\), so it takes one item from level \(\ell-1\) and two from level \(\ell\). 
The \(L-s\) bottom bundles therefore use \(L-s\) of the remaining triples at level \(\ell-1\). 
The other \(s\) triples supply one item to each of the \(3s\) intermediate bundles.

By the one-level calculation in \cref{wmms}, completing these intermediate bundles uses exactly \(2s\) triples of the same composition at level \(\ell\). 
The table gives \(2s\) triples of each composition at level $\ell$, so the \(2s\) triples of the other composition go to the \(2s\) bottom fillers. 
Thus either choice of the top composition gives a partition into bundles of base value \(W\), and that choice determines all bundle compositions up to permutations of identical items.

As in \cref{wmms}, denote the partition whose top bundle contains three average items by \(P_0\), and the partition whose top bundle contains two small items and one large item by \(P_1\). The value table in the proof of \cref{vmms} applies to both partitions. 
The only new case is a bottom bundle at level \(\ell-1\). In \(P_\tau\), each of its three main items has \(d_\tau\)-deficit one and \(d_{1-\tau}\)-deficit zero. Its filler has deficit zero for both types. Thus this bundle, like a bottom bundle at level \(\ell\), is worth \(\mu=4W-3\) to type \(\tau\) and \(\mu+3\) to type \(1-\tau\).

Consequently, for each \(\tau\in\{0, 1\}\), \(P_\tau\) is an MMS partition for type \(\tau\), as all \(4b-2\) bundles of \(P_\tau\) are worth \(\mu\) to that type. The bundles of \(P_\tau\) acceptable to type \(1-\tau\) are exactly its \(b\) bottom bundles. 
As in \cref{nomms}, every MMS allocation must use one of these two partitions, since every allocated bundle must have base value \(W\). Adding \(\Delta\) dummy singletons extends each \(P_\tau\) to an MMS partition into \(n\) bundles. The singletons are acceptable to both types, while the \(3b-2\) original top and intermediate bundles of  $P_\tau$ still are acceptable only to agents with valuation $v_\tau$. Thus, as in \cref{sec:dummy}, for every integer \(b\ge4\) the instance admits an MMS allocation if and only if at least \(3b-2\) agents have the same valuation.

\begin{proof}[Proof of \cref{thm:main} and \cref{thm:chores}]
    For the given \(n\ge14\), take \(n_0\) and \(n_1\) as equal as possible, and select $b$ as specified. Since \(n\) lies in (\ref{I}), the construction above gives an instance with no MMS allocation.
Since all values are integers, every allocation gives some agent goods value at most \(\mu-1\). 
For chores, the argument of \cref{infseqchores} applies to the same partitions and gives some agent cost at least \(\mu_c+1\), where \(\mu_c=4W+3\).
Finally, \(2^{\ell-1}<b\) gives \(2^{\ell+1}\le4b-2\le n\). 
Hence
\[
\mu<\mu_c=96\ell+71\le96\log n.
\]
The respective bounds are therefore \(1-\frac{1}{96\log n}\) for goods and \(1+\frac{1}{96\log n}\) for chores.

The construction has \(4n-3\Delta\) items.
Append \(3\Delta\) items \(e\) with \(w(e)=d_0(e)=d_1(e)=0\). 
This gives exactly \(4n\) items and preserves every bundle’s goods value and chore cost for both types. In the constructed MMS partition of each type, place three of the added items with each dummy singleton. Every bundle then has exactly four items.
\end{proof}

\section{Discussion}

\label{sec:discussion}

We compare our techniques with those of earlier works~\cite{KPW18-1, FST21, EG26}  that proved asymptotic upper bounds on approximate MMS allocations. All proofs, including ours, share the following features.

\begin{itemize}
\item The allocation instance is an IDO, i.e  all agents share a common preference order of items.
    \item Values of items are integers. There is a base valuation functions that all agents share. The individual valuations of agents are obtained by small perturbations of the base valuation. These perturbations do not change the preference order over items.
    \item The asymptotic upper bounds hold even with some agent redundancy.
\end{itemize}

The constructions in \cite{KPW18-1} and \cite{FST21} both use only two types of valuations, with a number of items  linear in $n$. In both constructions, the number of types of items was linear in $n$, and at least one MMS bundle had a linear number of items. Each of these two latter properties by itself is an obstacle in achieving impossibility bounds better that $(1 - \Omega(1/n))$-MMS.

In our work, we also have two types of valuations, but reduce the number of types of items to $O(\log n)$, and bound the size of MMS bundles by~4. This circumvents the obstacles that~\cite{KPW18-1,FST21} had, and allows us to get a bound of $(1 - \Omega(1/\log n))$-MMS.

The construction in \cite{EG26} is based on a different approach. 
For some number $k$ of agents,  
it also has an allocation instance with $O(k)$ items for which in every allocation, some agent gets at most $(1 - \Omega(1/k^2))$-MMS. 
This is a mild improvement over the bounds in~\cite{FST21}. The big improvement comes from having exponential agent redundancy. 
That is, even if the total number of agents $n$ is exponential in $k$, in every subset of $k$ agents, some agent gets at most $(1 - \Omega(1/k^2))$-MMS. 
This, combined with adding $n-k$ dummy items, each with value equal to the MMS, gives the $(1 - \Omega(1/\log^2 n))$-MMS upper bound (because $k = \Theta(\log n)$). 
The agent redundancy argument requires at least $n/k$ different valuations (in fact, the construction uses $n$ different valuations), unlike the other constructions.
On the other hand, it has the advantage of having very few items, $n + O(\log n)$. 
This is best possible in the sense that with $n + \log n$ items, goods MMS allocations always exist~\cite{feige2026} for large enough $n$. 
In contrast, if one insists on only two types of valuations functions, then $m > 3n/2$ is required, because for $m \le 3n/2$ MMS allocations always exist (left as an exercise to the reader).

\subsection*{AI declaration}

{The construction of the negative example (the main result of this paper) was proposed by ChatGPT 6.2. The human authors verified the correctness of the construction, simplified its presentation, and extended it to all sufficiently large $n$. }

{In~\cite{FG26-large}, the authors explicitly presented an allocation algorithm that approximates the MMS when each agent has one of two types of valuations. That algorithm suggested that for MMS allocations not to exist in this case, one should look for two valuations for which every {\em block matching} between their MMS partitions has width close to $n$. Moreover, when the size of MMS bundles is bounded, it was shown that this condition cannot hold if the number of types of items is $o(\log n)$. We would like to think that these structural properties were the trigger that directed ChatGPT 6.2 towards the design of the negative example presented in the current paper. However, we do not know if this is true.}  

\bibliographystyle{alpha}
\bibliography{main}

\appendix
\crefalias{section}{appendix}

\end{document}